\documentclass[aps,prl,reprint,superscriptaddress,floatfix]{revtex4-2}
\usepackage{amssymb}
\usepackage{graphicx}
\usepackage{dcolumn}
\usepackage{bm}
\usepackage{amsmath}
\usepackage[colorlinks,linkcolor=magenta,citecolor=blue,urlcolor=blue]{hyperref}

\begin{document}

\title{Aubry--Andr\'e critical value in the interparticle distance with quasiperiodic long-range interaction}
\author{Yun Zou}
\email{zouyun1022@outlook.com}
\affiliation{Independent researcher}

\begin{abstract}
	Two identical spinless particles on a one-dimensional lattice with a quasiperiodic long-range interaction separate exactly into center-of-mass and relative coordinates. At fixed total momentum, the relative coordinate---the interparticle distance---obeys an Aubry--Andr\'e model on a semi-infinite chain with momentum-dependent hopping. Its critical value varies with momentum and is identified from the long-time return probability, sharp at fixed momentum but smooth after averaging; the center-of-mass--relative entanglement entropy decreases smoothly. Above the largest critical value, the relative coordinate is localized, so the interparticle distance remains approximately constant, explaining the constant-distance walk in our earlier numerical work.
\end{abstract}

\maketitle

\emph{Introduction.}--- The Aubry--Andr\'e (AA) model localized a particle once a quasiperiodic potential
exceeds twice the hopping, through a sharp transition at a single critical value~\cite{harper1955,aubry1980analyticity,jitomirskaya1999,roati2008anderson,lahini2009observation,sinha2019kibble}. The criterion was established for a single particle. Whether two interacting particles obey it is unclear: the two-body problem has two coordinates and an interaction, neither of which appears in the single-particle case.

Previous work has placed both the quasiperiodicity and the interaction on single sites: a quasiperiodic on-site potential plus an on-site interaction, studied for two
particles~\cite{eilmes2001localization,dufour2012anderson,dominguezcastro2022localization}. In a many-body gas the same combination supports interaction-tunable mobility
edges~\cite{an2021interactions,wang2022observation,pomata2023seeking}. In these studies the quasiperiodicity resides in the potential, never in the interaction. 

Beyond the potential, the quasiperiodicity can instead be carried by the interaction. 
As a rule this breaks translation invariance, and only numerical studies
exist~\cite{kubala2021ergodicity,jie2022many,zhang2026interactioninduced}. 
The exception is an interaction depending only on the distance between the two particles: there the Hamiltonian remains translation invariant.
Such an interaction has also been studied in a many-body system, where mean-field theory gives an effective AA model~\cite{mondaini2017many}.
For two particles, our earlier numerical study found them walking together while maintaining an approximately constant interparticle distance~\cite{zou2026}.
That study supplied neither the reason for this walk nor the interaction strength at which it sets in.

\begin{figure}[tbp]
	\includegraphics[width=\columnwidth]{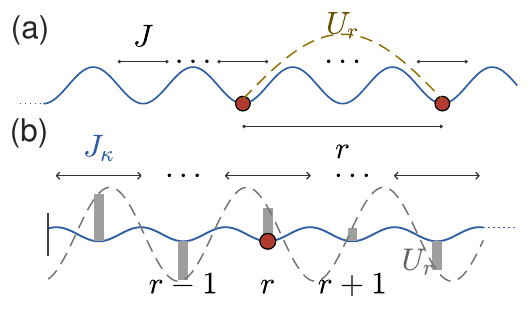}
	\caption{Two-particle model and its single-particle equivalent. (a) Two identical particles
		(red) on a one-dimensional lattice (blue) with nearest-neighbour hopping $J$. Their interaction $U_r$
		(dashed) depends only on their distance $r$ and is quasiperiodic in $r$. (b) The equivalent single-particle model: one particle (red) on the semi-infinite chain (blue) of integer sites $r\ge1$, with a hopping $J_\kappa$ set by the conserved total momentum $\kappa$, in the same quasiperiodic on-site potential $U_r$ (bars); the hard-core constraint of (a) excludes $r=0$, so the chain starts at $r=1$. Localization in $r$ means that the two particles keep an approximately fixed distance.
		}
	\label{fig1}
\end{figure}

In this Letter we show that a quasiperiodicity carried entirely by the interaction, with no on-site potential, makes the relative coordinate exactly AA, and the total momentum fixes its critical value.
Fig.~\ref{fig1}(a) shows the two-particle model: two spinless fermions or hard-core bosons on a one-dimensional lattice, with an interaction that depends only on their distance $r$. Since the Hamiltonian is then translation invariant, the total momentum $\kappa$ is conserved, and the center of mass decouples from the relative motion: the relative coordinate \(r\) obeys an AA model on the semi-infinite chain \(r\ge1\), with a hopping that depends on $\kappa$, as shown in Fig.~\ref{fig1}(b).

\emph{Model.---} We consider spinless fermions---equivalently, hard-core bosons---on a one-dimensional lattice with a quasiperiodic long-range interaction,
\begin{equation}
	\hat{H} = -J \sum_{i} \left( \hat{c}_{i}^{\dagger} \hat{c}_{i+1} + \mathrm{H.c.} \right)
	+ \sum_{i < j} U_{|i-j|}\, \hat{n}_i \hat{n}_j ,
	\label{eq:H}
\end{equation}
where $\hat c_i^\dagger$ ($\hat c_i$) creates (annihilates) a fermion on site $i$,
$\hat n_i=\hat c_i^\dagger\hat c_i$, and $J$ is the nearest-neighbour hopping. The interaction
$U_r=\Delta\cos(2\pi\beta r+\phi)$ depends only on the distance $r=|i-j|$, with $\Delta$,
$\beta$, and $\phi$ the modulation amplitude, spatial frequency, and phase. There is no on-site
potential: the quasiperiodicity resides entirely in the interaction. We take $J=1$ as the unit of energy; unless stated otherwise, numerical results are obtained for $\beta=(\sqrt5-1)/2$ and $\phi=0$.

\emph{Reduction to an AA chain.---} For particles at sites $i<j$, with center-of-mass and relative coordinates
$X=\tfrac12(i+j)$ and $r=j-i$ (the interparticle distance), simultaneous translation
$(i,j)\to(i{+}1,j{+}1)$ leaves both the uniform hopping and the interaction $U_r$ unchanged,
because $U_r$ depends on $r$ alone; the total momentum $\kappa$, conjugate to $X$, is therefore
conserved. At fixed $\kappa$ a hop that reduces the distance shifts $X$ by $\pm\tfrac12$, and
the two routes, $i\to i{+}1$ and $j\to j{-}1$, both take the distance to $r-1$ with phases
$e^{\pm i\kappa/2}$, which interfere to give $-2J\cos(\kappa/2)$. The relative coordinate therefore
obeys exactly
\begin{equation}
	h_\kappa=-2J\cos(\kappa/2)\sum_{r\ge1}\big(|r\rangle\langle r{+}1|+\mathrm{H.c.}\big)
	+\sum_{r\ge1}U_r\,|r\rangle\langle r|
	\label{eq:hk}
\end{equation}
on the semi-infinite chain $r\ge1$, with an open boundary at $r=1$ where double occupancy is
forbidden (see Supplemental Material~\cite{SM} for the derivation of Eq.~\eqref{eq:hk}). Eq.~\eqref{eq:hk} is \emph{exactly} the AA model~\cite{dominguez2019}, with hopping
$J_\kappa=2J\cos(\kappa/2)$ and potential strength $\Delta$; Fig.~\ref{fig1}(a) becomes
Fig.~\ref{fig1}(b) once the two positions are replaced by their distance $r$, leaving a single
particle on the chain $r\ge1$ in a quasiperiodic on-site potential. 

\begin{figure}[tbp]
	\includegraphics[width=\columnwidth]{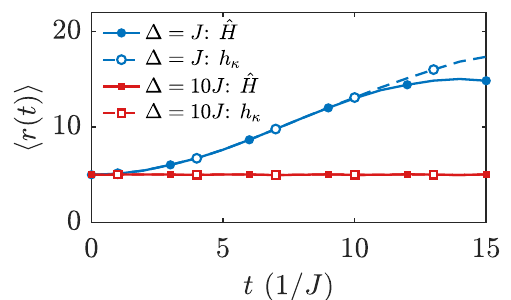}
	\caption{The reduced model against the two-body model. Mean distance $\langle r(t)\rangle$
		between the two particles, from the two-body Hamiltonian $\hat H$ (solid) and from the reduced
		single-particle $h_\kappa$ averaged over $\kappa$ (dashed), for two particles initially centered
		on a chain of $L=40$ sites, with $r_0=5$. At $\Delta=10J$ the curves coincide at all times; at
		$\Delta=J$ they differ only near the chain end. Blue circles: $\Delta=J$; red squares: $\Delta=10J$.}
	\label{fig2}
\end{figure}

More generally, for arbitrary \(U_r=U_{|i-j|}\), an eigenstate at fixed \(\kappa\) can be written as
\begin{equation}
	\Psi_{n\kappa}(i,j)
	=\frac{e^{i\kappa(i+j)/2}}{\sqrt{2\pi}}\psi_{n\kappa}(j-i),
	\label{eq:two-body-factorization}
\end{equation}
where \(\psi_{n\kappa}\) is an eigenstate of \(h_\kappa\) with eigenvalue \(E_{n\kappa}\).

The exact reduction also determines the real-space dynamics. For two
particles initially at center-of-mass position \(X_0\) and interparticle
distance \(r_0\), the two-particle wavefunction at sites \(i<j\) is
\begin{multline}
	\Psi(i,j;t)
	=\frac{1}{2\pi}\int_{-\pi}^{\pi}d\kappa\,
	e^{i\kappa[(i+j)/2-X_0]}\\
	\cdot\sum_n e^{-iE_{n\kappa}t}
	\psi_{n\kappa}(j-i)\psi_{n\kappa}^*(r_0).
	\label{eq:real-time-amplitude}
\end{multline}
Here \(E_{n\kappa}\) and \(\psi_{n\kappa}\) are the eigenvalues and
eigenstates of \(h_\kappa\). The probability density is
\(P(i,j,t)=|\Psi(i,j;t)|^2\), so the evolution can be obtained from the single-particle chain \(h_\kappa\), without constructing the two-body Hamiltonian (see Supplemental Material~\cite{SM} for the derivation of Eq.~\eqref{eq:real-time-amplitude}).

\begin{figure}[tbp]
	\includegraphics[width=\columnwidth]{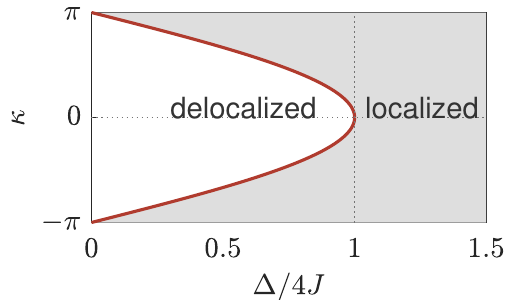}
	\caption{Phase diagram of the relative coordinate in the $(\Delta/4J,\kappa)$ plane. The solid (red)
		lines show the critical value $\Delta_c(\kappa)=4J\cos(\kappa/2)$: the relative coordinate is
		localized for $\Delta>\Delta_c(\kappa)$ (shaded) and delocalized for $\Delta<\Delta_c(\kappa)$
		(white). It is maximal at $\kappa=0$, where $\Delta_c=4J$, and vanishes at $\kappa=\pm\pi$, so
		any small $\Delta$ localizes the relative coordinate; for $\Delta>4J$ every momentum is
		localized.}
	\label{fig3}
\end{figure}

Fig.~\ref{fig2} confirms the reduction numerically: exact diagonalization (ED) of the two-body
$\hat H$ on $L=40$ sites and the $\kappa$-averaged $h_\kappa$ give the same mean distance for
$\Delta=10J$ at all times, and for $\Delta=J$ until the open boundary breaks translation
invariance. AA localization sets in when the potential exceeds twice this hopping,
$\Delta>2J_\kappa$, so that momentum enters only through $J_\kappa$:
\begin{equation}
	\Delta_c(\kappa) = 4J\big|\cos(\kappa/2)\big| ,
	\label{eq:Dc}
\end{equation}
shown in Fig.~\ref{fig3} for $\kappa\in[-\pi,\pi]$. 
For \(\Delta>\Delta_c(\kappa)\), the relative coordinate remains localized around its initial value; for \(\Delta<\Delta_c(\kappa)\), it spreads.
Mapping the two-particle problem onto single-particle AA localization identifies the approximately constant-distance walk~\cite{zou2026} as the localized phase of the chain $h_\kappa$.

\emph{Momentum selection.---} At fixed total
momentum the long-time average of the return
probability~\cite{torresherrera2015dynamics,nieuwenburg2019bloch} reduces to the single-particle
quantity
\begin{equation}
	Q_\kappa=\sum_n\big|\langle\psi_{n\kappa}|r_0\rangle\big|^4 ,
	\label{eq:Qk}
\end{equation}
the inverse participation ratio of the initial state $|r_0\rangle$ taken in the eigenbasis of
$h_\kappa$ rather than in the site basis. 
With $R$ the number of sites of the relative chain, a
spread eigenstate has weight $\sim1/R$ at every site, so all $R$ eigenstates contribute and
$Q_\kappa\sim1/R$; a localized eigenstate occupies only a few sites, so only those centered near
$r_0$ reach it and $Q_\kappa$ lies far above $1/R$.
The roles
of eigenstates and sites are thus interchanged with respect to the usual inverse participation
ratio $\sum_r|\psi_n(r)|^4$~\cite{herre2023ergodicity,sahoo2025stark}, which measures how far one eigenstate spreads.
Averaged over $r_0$, the return probability equals the eigenstate average of
the usual inverse participation ratio.
Although each $\kappa$ has its own critical value, two particles placed at definite positions necessarily have a broad
total-momentum distribution, so their response
averages over a range of $\Delta_c(\kappa)$ and shows only a smooth crossover. 

\begin{figure}[tbp]
	\includegraphics[width=\columnwidth]{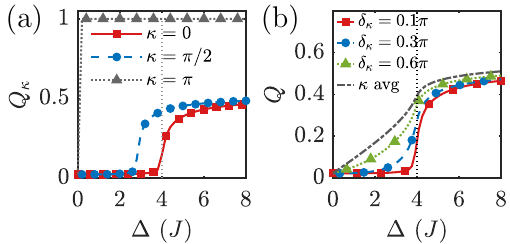}
	\caption{The critical value selected by the total momentum. (a) Long-time return probability
		$Q_\kappa$ of the relative coordinate against the interaction strength $\Delta$, at fixed total
		momentum $\kappa=0$ (red squares), $\kappa=\pi/2$ (blue circles) and $\kappa=\pi$ (grey
		triangles). The $\kappa=0$ and $\pi/2$ curves rise at their own $\Delta_c(\kappa)$; at $\kappa=\pi$ the
		interparticle distance cannot change, so $Q_\kappa\equiv1$.
		(b) The same quantity averaged over a momentum distribution of width $\delta_\kappa=0.1\pi$
		(red squares), $0.3\pi$ (blue circles) and $0.6\pi$ (green triangles) centered at $\kappa_0=0$,
		and over all $\kappa$ (grey dash-dotted): the step at $\Delta_c(\kappa_0)$ sharpens as
		$\delta_\kappa$ decreases, and the uniform average is the smooth crossover measured by two
		particles at definite positions. The vertical dotted line in both panels marks $\Delta=4J$, the
		critical value at $\kappa=0$. Data for $R=89$, with $r_0=45$.}
	\label{fig4}
\end{figure}

Fig.~\ref{fig4}(a) shows $Q_\kappa$ for $\kappa=0$, $\pi/2$ and $\pi$, i.e. for critical
values from $4J$ down to zero. Each curve rises steeply at its own
$\Delta_c(\kappa)$, so the single-particle transition of Eq.~\eqref{eq:Dc} becomes
momentum-resolved: delocalized below $\Delta_c(\kappa)$ and localized above, with the critical
value moving from $4J$ at $\kappa=0$ to zero at $\kappa=\pi$. 
At $\kappa=\pi$ the two paths that change the distance interfere destructively, so $J_\pi=0$
and the distance cannot change for any $\Delta$: $Q_\pi=1$.

The momentum average then reads
\begin{equation}
	Q(\Delta)=\frac{1}{2\pi}\int_{-\pi}^{\pi}\!d\kappa\,|F(\kappa)|^2\,Q_\kappa ,
	\label{eq:Q}
\end{equation}
where $|F(\kappa)|^2$ is the momentum distribution of the prepared state,
normalized as
$\frac{1}{2\pi}\int_{-\pi}^{\pi}\!d\kappa\,|F(\kappa)|^2=1$.
Fig.~\ref{fig4}(b) shows $Q(\Delta)$ for Gaussian $|F(\kappa)|^2$ of width
$\delta_\kappa=0.1\pi$, $0.3\pi$ and $0.6\pi$ centered at $\kappa_0=0$, and for
a uniform distribution. The step at $\Delta_c(\kappa_0)$ sharpens as $\delta_\kappa$ decreases.

\begin{figure}[tbp]
	\includegraphics[width=\columnwidth]{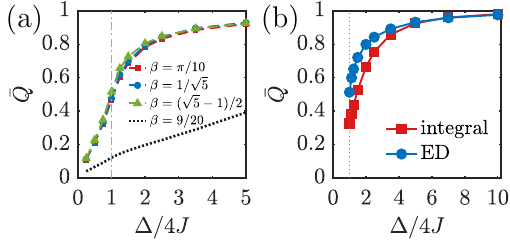}
	\caption{Approximate return probability. (a) Long-time return
		probability $\bar Q$ averaged over $r_0$ and over $\kappa$, against $\Delta/4J$, for three
		irrational $\beta=\pi/10$ (red squares), $1/\sqrt5$ (blue circles) and $(\sqrt5-1)/2$ (green
		triangles), and for the rational $\beta=9/20$ (black dotted). The three irrational cases lie close to one another, whereas the rational case stays near the delocalized value and shows no
		transition. (b) The same quantity for $\beta=(\sqrt5-1)/2$ from ED with $r_0$ averaging (blue
		circles) and from Eq.~\eqref{eq:Qbar} (red squares); the deviation near
		$\Delta=4J$ reflects the finite chain and the single-exponential envelope. Data for $R=129$; the irrational $\beta$ are chosen with continued-fraction denominators well below $R$, so that the potential does not repeat within the chain.}
	\label{fig5}
\end{figure}

\emph{Approximate return probability.---} The quantity $Q_\kappa$ of Eq.~\eqref{eq:Qk} depends on $r_0$ and
$\phi$ only through their combination $2\pi\beta r_0+\phi$: shifting $r_0\to r_0+1$ is equivalent
to $\phi\to\phi+2\pi\beta$.
For irrational $\beta$ this phase sweeps uniformly as $r_0$ varies, so averaging over $r_0$ is
equivalent to averaging over $\phi$~\cite{weyl1916ber}. 
Since the AA localization length
$\xi=1/\ln[\Delta/(2J_\kappa)]$~\cite{aubry1980analyticity,larcher2009effects,szab2018non}
does not involve $\beta$, all irrational $\beta$ have the same average decay rate in the strongly localized regime $\Delta\gg J_\kappa$, where $Q_\kappa$ is close to unity and the residual $\beta$ dependence is weak, so that their averaged curves are approximately the same.
Because $\kappa$ enters $h_\kappa$ only through $J_\kappa$, the
$r_0$-averaged $Q_\kappa$ is then approximately a function of
$\Delta/J_\kappa$ alone. Here $\bar Q(\Delta)$ denotes the return probability
averaged over both $r_0$ and $\kappa$, and it is approximately the same curve
for different irrational $\beta$.
Fig.~\ref{fig5}(a) shows this approximate closeness: the three irrational
$\beta$ lie close to one another, while a rational $\beta=p/q$ shows no
transition---its curve stays far below.

The approximate common curve follows from a single one-dimensional integral. For $\Delta>4J$ every $\kappa$ lies in the localized phase, where the localization length $\xi(\kappa)$ is the same for all eigenstates at a given $\kappa$. Replacing each eigenstate in $Q_\kappa$ of Eq.~\eqref{eq:Qk} by an exponential profile with this localization length and averaging over $\kappa$ gives
\begin{equation}
	\bar Q(\Delta)=\frac{1}{2\pi}\int_{-\pi}^{\pi}\!d\kappa\,
	\Theta\!\big(\Delta>4J\cos\tfrac{\kappa}{2}\big)\,
	\frac{(1-q)(1+q^{2})}{(1+q)^{3}} ,
	\label{eq:Qbar}
\end{equation}
with $\Theta$ the step function and
$q=|\psi_{n\kappa}(r+1)|^2/|\psi_{n\kappa}(r)|^2=e^{-2/\xi(\kappa)}$ the factor by which the probability decays per site. 
Eq.~\eqref{eq:Qbar} reproduces, without any ED of the two-body problem, the curve of
Fig.~\ref{fig5}(b), and is accurate for $\Delta\gg4J$; the deviation
at $\Delta\sim4J$ comes from the approximations behind it
(see Supplemental Material~\cite{SM} for the
derivation of Eq.~\eqref{eq:Qbar}).

\emph{Entanglement.---} The reduction to center-of-mass and relative coordinates,
$X=\tfrac12(i+j)$ and $r=j-i$, also fixes how strongly these two degrees of freedom are entangled.
The bipartition is set by $X$ and $r$ rather than by the
particles~\cite{barnum2004subsystem,a2004quantum}; tracing out either coordinate leaves
$\rho_{\rm rel}={\rm Tr}_{\rm CM}\,|\Psi\rangle\langle\Psi|$ or
$\rho_{\rm CM}={\rm Tr}_{\rm rel}\,|\Psi\rangle\langle\Psi|$, and the von Neumann entropy
\begin{equation}
	S(\rho)\equiv-{\rm Tr}\big(\rho\ln\rho\big),\qquad
	S_{\rm CM:rel}=S(\rho_{\rm rel})=S(\rho_{\rm CM}),
	\label{eq:S}
\end{equation}
is the standard entanglement measure for such a
bipartition~\cite{a2008entanglement,affleck2009entanglement,horodecki2009quantum,ferreira2022quantum,zhong2025quantum}.
It vanishes only for a product state. All entropies below are time averages,
$\bar S_{\rm CM:rel}=\frac1T\int_0^T S_{\rm CM:rel}(t)\,dt$.

\begin{figure}[tbp]
	\includegraphics[width=\columnwidth]{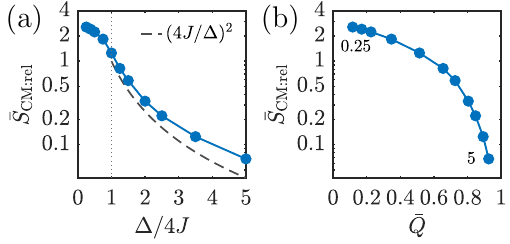}
	\caption{Suppression of the center-of-mass--relative-coordinate entropy. (a) Time-averaged
		$\bar S_{\rm CM:rel}$ against $\Delta/4J$, with a logarithmic vertical scale; the grey dashed line
		is the $(4J/\Delta)^2$ reference, and the vertical dotted line marks $\Delta=4J$, above which every
		$\kappa$ is localized. (b) The same data against $\bar Q$, with the corresponding $\Delta/4J$ values marked at the two ends.
		Here the two particles are initially centered on a chain of $L=40$ sites at distance $r_0=5$, and $\bar S_{\rm CM:rel}$ is averaged over $t\in[0,40]$. Both panels use the same data set; the entropy is evaluated by two-body ED
		and $\bar Q$ from the $\kappa$-averaged single-particle chain.}
	\label{fig6}
\end{figure}

For each $\kappa$ the relative-coordinate state is
$|\varphi_\kappa(t)\rangle=e^{-ih_\kappa t}|r_0\rangle$; tracing out the center of mass then gives
$\rho_{\rm rel}=\frac{1}{2\pi}\int_{-\pi}^{\pi}d\kappa\,|F(\kappa)|^2
|\varphi_\kappa\rangle\langle\varphi_\kappa|$, a mixture of
these states weighted by the preparation. 
Since $h_\kappa$ depends on $\Delta$ and $J_\kappa$ only through $\Delta/|J_\kappa|$: $\Delta$ multiplies the potential and $J_\kappa$ the hopping, so dividing by $2J_\kappa$ leaves the single parameter $\Delta/2J_\kappa$.
As this ratio grows past unity, the localization length
$\xi_\kappa=1/\ln[\Delta/(2|J_\kappa|)]$ shrinks; each
$|\varphi_\kappa\rangle$ remains localized near $|r_0\rangle$, and
$|\Psi\rangle$ approaches a product of a center-of-mass state and $|r_0\rangle$.
Between neighboring sites the probability drops by approximately $e^{-2/\xi_\kappa}=(2J_\kappa/\Delta)^2$, largest at $\kappa=0$ where it is $(4J/\Delta)^2$. 
The departure of each $|\varphi_\kappa\rangle$ from $|r_0\rangle$ is set by this ratio, and
$\bar S_{\rm CM:rel}$ tracks that departure, so it falls on the same scale. 
Unlike $Q_\kappa$, which steps at $\Delta_c(\kappa)$, the averaged
$\bar S_{\rm CM:rel}$ has no such step and decreases smoothly towards zero;
Fig.~\ref{fig6}(a) shows this smooth fall on the $(4J/\Delta)^2$ scale.
When plotted against the averaged return probability $\bar Q$, it decreases
monotonically, as shown in Fig.~\ref{fig6}(b).

\emph{Discussion.---} The interaction is within experimental reach: a long-range coupling
between atoms that alternates in sign with their separation 
can arise in a ring cavity, where a running-wave mode couples to all atoms at once~\cite{mivehvar2021cavity,frank2026fate}.
On a lattice of spacing $a$ this alternation has period the cavity wavelength
$\lambda_c$, giving $U_r=\Delta\cos(2\pi\beta r)$ with $\beta=a/\lambda_c$; for irrational $\beta$
the sequence $U_r$ never repeats, which is exactly the quasiperiodic modulation of the AA model.
The mechanism underlies cavity QED with quantum gases~\cite{ritsch2013cold}, cavity-mediated
long-range interactions in optical lattices~\cite{landig2016quantum,sharma2022quantum}, and
photon-mediated one-dimensional couplings along photonic-crystal
waveguides~\cite{goban2014atom,hood2016atom}. Finite-range corrections, arising when the cavity supports several modes~\cite{karpov2022light}, modify $U_r$ only at large distances and leave the
results essentially unchanged for $\Delta\gg4J$.

At fixed total momentum, two particles whose interaction is quasiperiodic realize the Aubry--Andr\'e problem in their relative
coordinate. Three features distinguish this from earlier  two-particle studies in which the quasiperiodicity sits
in a single-particle potential~\cite{eilmes1999two,dufour2012anderson,thongjaomayum2020multifractality}:
(i) no on-site potential is applied, the quasiperiodicity residing entirely in the interaction;
(ii) the resulting relative problem is exactly AA, with a momentum-dependent hopping;
(iii) the mechanism yields a momentum-resolved transition.
More broadly, the reduction turns an interacting two-body problem into a one-dimensional single-particle one: the AA relative chain yields the critical line analytically, and its eigenstates determine the dynamics without two-body diagonalization.
Two parameters control the relative coordinate independently:
the interaction strength $\Delta$ sets the quasiperiodic potential, while $\kappa$ sets the kinetic
energy, since $J_\kappa=2J\cos(\kappa/2)$ falls from $2J$ at $\kappa=0$ to zero at $\kappa=\pi$, at
which point the coordinate freezes whatever $\Delta$.

The two-body behavior does not disappear at $N=3$, but only part of it
survives. For $N=3$ with $L=31$ starting from the evenly spaced $(10,15,20)$,
the two nearest-neighbor interparticle distances stay approximately constant at $r_0=5$ for large
$\Delta$ in finite-size exact diagonalization. 
Three particles have three interparticle distances; a single move changes two of them. 
The center of mass separates for any $N$,
leaving $N-1$ relative coordinates; the full reduction to an AA chain, by contrast,
is special to $N=2$, for $N\ge3$ the interparticle distances remain
coupled, so its critical value does not
extend to $N=3$. The full three-body relative problem is left for future work
(see Supplemental Material~\cite{SM} for a related example).

\begin{acknowledgments}
	We thank teachers for helpful guidance.
\end{acknowledgments}

\noindent\textit{Data availability.---} Data are available from the corresponding author upon reasonable request.
	
	\bibliography{refs}

\end{document}